\documentclass[acmsmall,screen,nonacm]{acmart}

\usepackage[english]{babel} 
\usepackage[linesnumbered,ruled,vlined]{algorithm2e}

\SetCommentSty{mycommfont}

\usepackage{caption}
\usepackage{subcaption}
\usepackage{multirow}
\usepackage{listings}
\usepackage{lipsum}
\usepackage{float}
\usepackage[inline]{enumitem}
\usepackage{booktabs}
\usepackage{tabularx}
\usepackage{array}
\usepackage{makecell}
\usepackage{balance}
\usepackage{url}
\usepackage{soul}
\usepackage[all]{nowidow}
\usepackage{pifont}
\usepackage{wrapfig}
\usepackage{threeparttable}
\usepackage{microtype}
\usepackage{tikz}
\usepackage{pgf-pie}
\usepackage{pgfplots}
\usepackage{xcolor}
\usepackage{tcolorbox}
\setkeys{Gin}{draft=false}

\pgfplotsset{compat=1.18}
\usetikzlibrary{pgfplots.groupplots}

\definecolor{FSEColor1}{RGB}{38,70,83}      
\definecolor{FSEColor2}{RGB}{40,114,113}    
\definecolor{FSEColor3}{RGB}{42,157,140}    
\definecolor{FSEColor4}{RGB}{138,176,125}   
\definecolor{FSEColor5}{RGB}{233,196,107}   
\definecolor{FSEColor6}{RGB}{243,162,97}    
\definecolor{FSEColor7}{RGB}{230,111,81}    

\colorlet{GCCColor}{FSEColor1}       
\colorlet{LLVMColor}{FSEColor7}      

\colorlet{ReportedColor}{FSEColor1}  
\colorlet{InferredColor}{FSEColor3}  
\colorlet{UnknownColor}{FSEColor5}   

\colorlet{FixedColor}{FSEColor3}     
\colorlet{PartialColor}{FSEColor5}   
\colorlet{OpenColor}{FSEColor7}      

\colorlet{CColor}{FSEColor2!65!white}        
\colorlet{CppColor}{FSEColor6!65!white}      

\colorlet{SrcOnlyColor}{FSEColor3!60!white}  
\colorlet{SrcIRColor}{FSEColor5!70!white}    
\colorlet{IROnlyColor}{FSEColor7!60!white}   
\colorlet{InvalidBugColor}{gray!45}

\pgfplotsset{
    rqaxis/.style={
        axis line style={black},
        tick style={black},
        grid style={gray!35,dashed},
        label style={font=\small},
        tick label style={font=\scriptsize},
        legend style={
            draw=black,
            fill=white,
            font=\small,
            rounded corners=0pt
        }
    }
}

\definecolor{mGreen}{rgb}{0,0.6,0}
\definecolor{mGray}{rgb}{0.5,0.5,0.5}
\definecolor{mPurple}{rgb}{0.58,0,0.82}
\definecolor{backgroundColour}{rgb}{0.95,0.95,0.92}

\newcommand{\parhead}[1]{  \par\addvspace{0.5\baselineskip}\noindent\textbf{#1}}

\renewcommand\footnotetextcopyrightpermission[1]{} 

\setcopyright{acmlicensed}
\copyrightyear{2027}
\acmYear{2027}
\acmDOI{XXXXXXX.XXXXXXX}

\acmConference[XX 2027]{ACM International Conference on XXX}{2027}{XXX}
\acmBooktitle{Proceedings of ACM International Conference on XXX}
\acmISBN{978-1-4503-XXXX-X/18/06}

\begin{document}

\title[Understanding Optimization Bugs Across GCC and LLVM]{Understanding Optimization Bugs Across GCC and LLVM: An Empirical Study of Failures and Reproducibility}

\author{Abdullah Al Noman}
\email{Abdullah\_Noman1@baylor.edu}
\affiliation{
	\institution{Baylor University}
    \city{Waco}
	\state{Texas}
	\country{USA}
}

\author{Jace Yarborough}
\email{Jace\_Yarborough1@baylor.edu}
\affiliation{
	\institution{Baylor University}
    \city{Waco}
	\state{Texas}
	\country{USA}
}

\author{Mengfei Ren}
\authornote{Corresponding author}
\email{Mengfei\_Ren@baylor.edu}
\affiliation{
	\institution{Baylor University}
    \city{Waco}
	\state{Texas}
	\country{USA}
}

\author{Hailong Jiang}
\email{hjiang@ysu.edu}
\affiliation{%
	\institution{Youngstown State University}
    \city{Youngstown}
	\state{Ohio}
	\country{USA}
}

\author{Sihong He}
\email{sihong.he@uta.edu}
\affiliation{
	\institution{University of Texas at Arlington}
    \city{Arlington}
	\state{Texas}
	\country{USA}
}

\author{Xinda Wang}
\email{xinda.wang@utdallas.edu}
\affiliation{
	\institution{University of Texas at Dallas}
    \city{Dallas}
	\state{Texas}
	\country{USA}
}

\renewcommand{\shortauthors}{Noman et al.}

\begin{abstract}
Modern compilers rely on increasingly complex optimization pipelines to improve program performance while preserving program semantics. When these optimizations fail, they can cause subtle miscompilations, crashes, and other incorrect behaviors. Although prior compiler testing research has detected many optimization bugs, the available evidence remains fragmented between individual studies and compiler repositories. This fragmentation limits our understanding of how such bugs manifest across compiler infrastructures, what artifacts are preserved for subsequent analysis, and whether historical failures can be reliably reproduced.

In this paper, we present an empirical cross-compiler study of optimization bugs in GCC and LLVM. Our goal is to establish a systematic empirical foundation for understanding these failures and improving future optimization-oriented compiler testing. We systematically collect bugs reported by previous compiler testing studies, map them to the corresponding compiler repository records, and analyze 196 GCC and 296 LLVM optimization bugs. Our results show both shared patterns and substantial differences between compilers. Wrong code is the most frequent failure type in both compilers, while bug concentration differs across compiler components and optimization passes. Artifact support differs even more strongly. Only 32.7\% of GCC bugs preserve an original Proof-of-Concept (PoC), whereas every valid LLVM case does, with LLVM artifacts spanning source code and intermediate representation. For all 132 GCC bugs without an original PoC, our AI-assisted procedure generated standalone PoCs that were subsequently validated against the reported failures. These findings provide empirical evidence for designing optimization-oriented testing and preserving reusable compiler bug artifacts.

\end{abstract}



\maketitle

\section{Introduction} \label{sec:intro}
Modern optimizing C compilers perform a large number of program transformations
to improve execution performance, reduce code size, and simplify generated code.
These transformations are expected to preserve program semantics, but defects in
optimization passes, analyses, or their interactions can cause a successfully
compiled program to behave incorrectly. Such failures are particularly concerning
when they do not prevent compilation but instead produce incorrect executable
programs~\cite{Xu2023SilentBugs,Zhou2021OptEmpirical}. Since many optimization
bugs appear only under particular optimization settings, program structures, or
transformation sequences, it remains a challenge to expose them in compiler
testing.

Compiler testing research has developed a broad range of techniques for detecting
such failures. Random differential testing~\cite{Yang2011Csmith,Livinskii2020YARPGen},
semantics preserving mutation~\cite{Le2014EMI}, greybox fuzzing~\cite{EvenMendoza2023GrayC},
optimization directed testing~\cite{Jiang2022CTOS,Kwon2025OptiMuzz}, and
translation validation~\cite{Lopes2021Alive2} have collectively revealed large
numbers of defects in production compilers. Recent studies have increasingly
targeted optimization behavior directly, including optimization sequences,
loop transformations, compilation spaces, and optimization specific program
patterns~\cite{Livinskii2023LoopFuzzing,Wu2025ATLAS,Kwon2025OptiMuzz}.

Though optimization bugs have received substantial attention in compiler testing research, evidence about these failures remains fragmented across individual studies and compiler repositories. Current testing studies reveal bugs through particular testing techniques and experimental settings, while compiler repositories preserve additional information about how reported failures are diagnosed, discussed, fixed, and reproduced. Examining either source in isolation therefore provides only a partial view of the optimization bugs exposed by prior research. This motivates a closer examination of what optimization
bugs existing testing techniques have actually revealed, how these bugs are characterized, and
what evidence is preserved for further analysis and testing.

Prior empirical studies have examined compiler bug characteristics, practical impact, security relevance, and optimization behavior~\cite{Sun2016BugsStudy,Marcozzi2019CompilerFuzzing,Zhou2021OptEmpirical,Xu2023SilentBugs}.
Repository based studies have also characterized GCC and LLVM optimization bugs using symptoms, affected components, root causes, and optimization related features~\cite{Zhou2021OptEmpirical}.
However, these studies provide limited insight into the artifacts associated with bugs reported by prior compiler testing research and whether those failures can be subsequently reproduced and analyzed.

To address this gap, our goal in this study is to establish a systematic empirical
understanding of optimization bugs across GCC and LLVM and to use this evidence
to enhance future optimization oriented compiler testing. We first construct a
dataset of bugs reported by prior compiler testing and related studies, deduplicate
them at the compiler repository level, and classify their relationship with compiler
optimization. The resulting dataset contains optimization bugs from both GCC and
LLVM and enables comparison across failure types, compiler components,
optimization passes and modules, root-cause information, and bug-fixing
characteristics. We further examine the Proof-of-Concept (PoC) artifacts associated with these bugs and
compare how well GCC and LLVM reports support subsequent reproduction and
analysis. We organize our empirical analysis around the following research
questions:

\begin{itemize}[leftmargin=5mm]
    \item \textbf{RQ1:} \textit{What characteristics do optimization bugs exhibit across
    GCC and LLVM?}

    \item \textbf{RQ2:} \textit{How available are Proofs of Concept for optimization bugs,
    and how are they represented across GCC and LLVM?}

    \item \textbf{RQ3:} \textit{To what extent can missing PoCs be generated
    and validated?}
\end{itemize}

Our results reveal both shared patterns and substantial cross compiler
differences. \texttt{Wrong code} is the dominant failure type in both GCC and LLVM,
accounting for approximately half of the optimization bugs in each compiler.
However, their structural distributions differ. GCC bugs are strongly
concentrated in a single compiler component but distributed across many passes
and modules, whereas LLVM exhibits less component-level concentration but
stronger concentration among several frequently associated passes and modules.
GCC reports also provide explicit root-cause information more frequently, while
LLVM contains a larger proportion of bugs with longer fixing periods.

Moreover, PoC availability and representation differ substantially. Most GCC bugs
lack an original repository PoC, whereas every valid LLVM bug preserves one.
The available artifacts are heterogeneous in both source language and compiler
representation, with LLVM PoCs spanning source code, LLVM IR, and combinations
of both.
For the 132 GCC bugs without an original repository PoC, our AI-assisted
procedure generates standalone PoCs for all cases in a single attempt, and all
generated PoCs reproduce the reported failures without manual modification
under the specified compiler configurations.

In summary, this paper makes the following contributions:
\begin{itemize}[leftmargin=5mm]
    \item We construct a cross-compiler dataset of GCC and LLVM bugs reported
    by prior compiler testing studies and map these cases to their corresponding repository records, integrating literature evidence with detailed repository metadata.

    \item We characterize optimization bugs across GCC and LLVM in terms of failure
    types, compiler components, optimization passes and modules, root-cause
    availability, and bug-fixing characteristics, revealing both shared failure
    patterns and compiler-specific structural differences.

    \item We characterize the availability and representation of optimization bug
    PoCs across GCC and LLVM, and demonstrate that all 132 GCC cases without
    original repository PoCs can be reconstructed and validated through our
    AI-assisted procedure.

    \item We derive implications for optimization-oriented compiler testing,
    historical bug reuse, and AI-assisted bug reproduction from the observed
    cross-compiler differences.
\end{itemize}
\section{Dataset Construction and Study Overview}
\label{sec:dataset}

\begin{figure}[t!]
    \centering
    \includegraphics[width=0.9\linewidth]{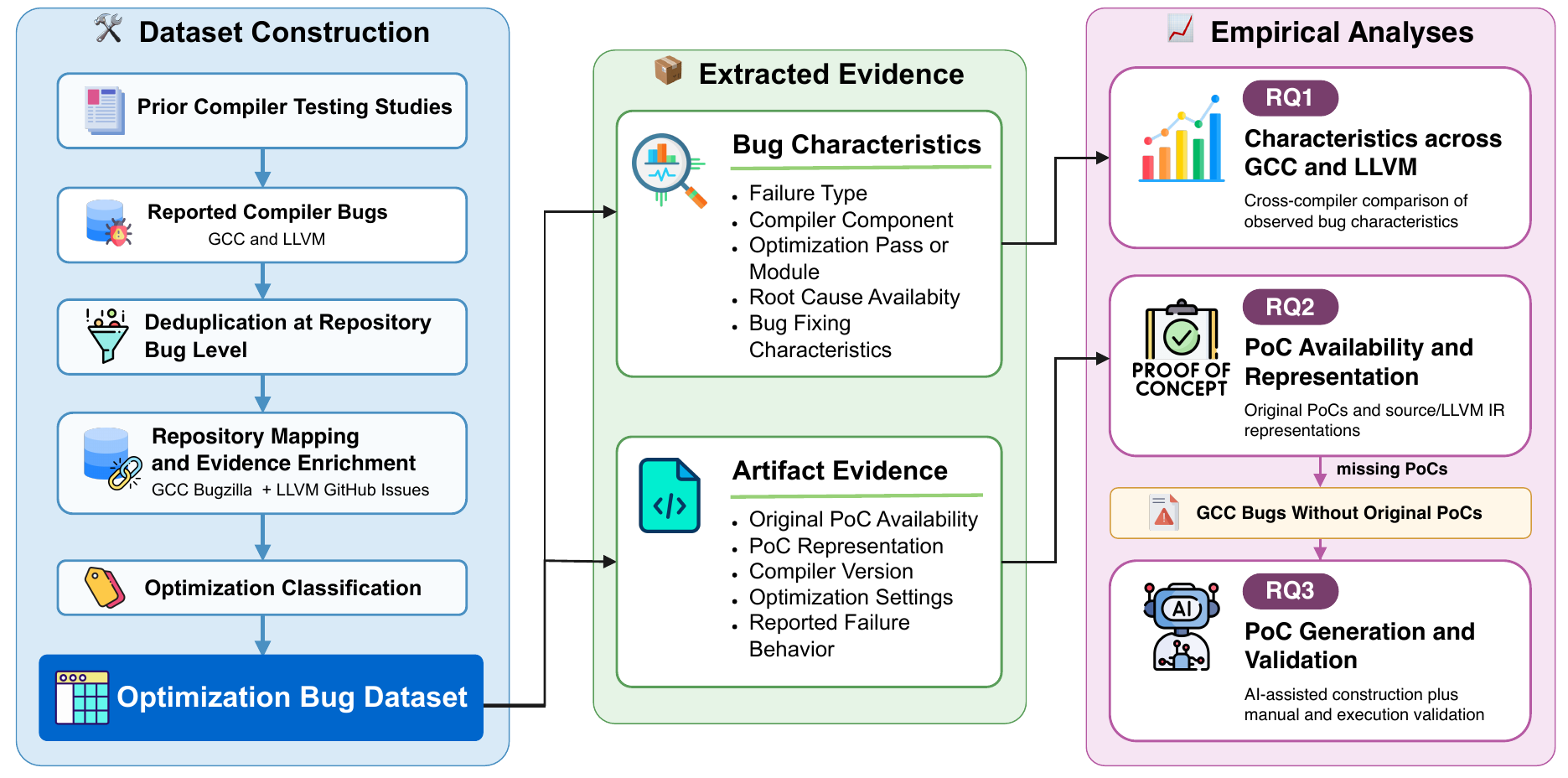}
    \caption{Overview of dataset construction and its mapping to the three research questions.}
    \label{fig:study-overview}
    \vspace{-5mm}
\end{figure}

This section describes the construction of the dataset and its use across the three research questions. We collect bugs reported by prior compiler testing studies, map them to GCC and LLVM repository records, classify their relationship with optimization, and extract the metadata and artifacts used in subsequent analyses. Figure~\ref{fig:study-overview} summarizes this process and the evidence used in RQ1 to RQ3.

\subsection{Bug Collection} \label{sec:bug-collect}
We collect compiler bugs reported by prior studies on C and C++ compiler testing and bug detection. Our primary collection covers studies published from 2016 to 2026. We search DBLP, ACM Digital Library, IEEE Xplore, and SpringerLink, focusing on major conferences and journals in software engineering, security, and programming languages. We use combinations of terms related to compiler testing, compiler fuzzing, compiler bugs, GCC, LLVM, and compiler optimization to identify candidate studies, and manually inspect the retrieved papers to determine whether they report identifiable GCC or LLVM bugs relevant to compiler correctness. We further apply backward reference tracing to retained studies to identify additional relevant work. We additionally include a small number of earlier foundational studies (e.g., Csmith~\cite{Yang2011Csmith}) when their reported bugs are included in the empirical dataset analyzed in this work. After manual screening, 36 studies are retained for bug collection.

For each study, we extract the compiler bugs explicitly reported by the authors.
A reported bug may be identified through a repository ID, a repository URL, compiler version, failure description, code example, or other information provided by the study.
We retain the reporting study for each case so that bugs reported by multiple papers can still be traced to their original sources.
We then deduplicate the collected cases at the compiler repository level.
Reports that refer to the same compiler and repository bug ID are treated as the same compiler bug.
A bug reported by multiple studies therefore contributes one unique bug to the dataset, while all reporting studies remain associated with that bug in the collected metadata.
After deduplication, the dataset contains \textbf{287} unique GCC bugs and \textbf{399} unique LLVM bugs.

\subsection{Bug Mapping and Optimization Classification}
We trace each reported case to its corresponding record in the official compiler
repository, including GCC Bugzilla~\footnote{\url{https://gcc.gnu.org/bugzilla/}}
and LLVM GitHub Issues~\footnote{\url{https://github.com/llvm/llvm-project/issues}}.
When a study provides a repository bug ID, we use it directly for mapping.
Otherwise, we use information reported in the study, such as the compiler version,
affected component, failure description, code example, or optimization setting,
to locate the corresponding repository entry.
Additionally, LLVM migrated its issue tracking from Bugzilla to GitHub in November 2021.
For older LLVM bugs, prior studies may report the original Bugzilla ID rather than
the current GitHub issue number. We use the Bugzilla ID to identify the
corresponding migrated issue when needed.

The repository records provide additional information that is not fully
reported in the original studies, including developer discussions, affected
compiler versions, optimization settings, patches, and Proofs-of-Concepts (PoCs). We use this
information to determine whether compiler optimization contributes to the reported
failure. Our classification considers repository component information, affected
passes, failing and passing optimization settings, developer discussions, patch
descriptions, and the reported behavior.
We classify each bug into one of three categories according to how its relationship with compiler optimization can be established from the available evidence:
\begin{itemize}[leftmargin=5mm]
    \item \verb|optimization-involved|: the available evidence directly associates
    the reported failure with an optimization component, pass, or transformation;
    
    \item \verb|partially-involved|: optimization contributes to or exposes the observed failure, but the failure also involves another compiler component or behavior;
    
    \item \verb|non-optimization|: available evidence does not indicate that compiler optimization introduces or contributes to the reported failure.
\end{itemize}
We retain the \verb|optimization-involved| and \verb|partially-involved| cases for
subsequent analysis. The resulting optimization bug dataset contains \textbf{196} GCC bugs and \textbf{296} LLVM bugs.

\subsection{Data Extraction} \label{sec:data-extract}

For each retained bug, we record the metadata required for subsequent analyses, including compiler and repository information, optimization classification, failure characteristics, compiler component or pass, root cause information, PoC artifacts, and fixing information.
We obtain repository information from the corresponding GCC or LLVM bug record.
The compiler component as reported by the repository is recorded. When a more
specific pass, library, or module is identified in the source study, repository
discussion, or patch, we record it separately. This allows us to distinguish the
repository level component from the more specific compiler unit or optimization
pass associated with the reported failure.

Furthermore, we classify the observed failure behavior into categories including wrong code,
internal compiler errors, runtime crashes, compile time resource problems,
diagnostic or debug errors, and missed optimizations. When available, we also
record the optimization setting and triggering program features, such as the
optimization level or option, source level pattern, or pass specific context.

The root cause information is recorded separately from the affected component and
optimization classification. A root cause is labeled as \verb|reported| when it is
explicitly described in the source study or repository record, \verb|inferred| when
it can be identified from developer discussions, patches, or other repository
evidence, and \verb|unknown| when no root cause can be determined from the
available information. For fixing information, we record whether the bug is
reported as fixed and the fixing period when it can be determined from the
repository record. We define the fixing period as the number of days from the bug report was first filed to the date the corresponding fix was committed to the compiler repository.
Otherwise, the fixing period is recorded as \verb|unknown|.

Moreover, we record compiler specific artifact information when applicable.
An original PoC is a test case available from the corresponding official compiler repository before our reconstruction process. 
For LLVM, we record whether an
available PoC is provided as source code, LLVM IR, or both. For GCC bugs without
an original PoC, we record whether an AI assisted candidate PoC is constructed
and whether it is subsequently validated against the reported failure. The PoC
construction and validation procedures are described in
Section~\ref{sec:recover-poc}.
\section{Characteristics of Optimization Bugs Across GCC and LLVM}
\label{sec:rq1}
 
In this section, we study the characteristics of optimization bugs in GCC and LLVM along five dimensions: \textit{failure type}, \textit{affected compiler component}, \textit{optimization pass and modules}, \textit{root cause availability}, and \textit{fix status and fixing period}. 
Since GCC and LLVM use different compiler components and optimization passes, we analyze each compiler using the categories recorded in its bug reports and compare the two when the attributes describe comparable behavior. For each dimension, we report both the number and percentage of bugs within each compiler. Attributes that cannot be identified from the available evidence are recorded as \textit{unknown}.

\subsection{Failure Types} \label{sec:failure-types}
We first study how optimization bugs manifest when triggered. Failure type captures the observable behavior of a bug and affects how the failure can be detected during compiler testing. Some failures are visible during compilation, such as an internal compiler error, assertion failure, or segmentation fault. Others allow compilation to complete and require checking the behavior of the generated program, as in wrong-code bugs.

To classify common failure types, we first determine the observed behavior from the corresponding repository evidence. For GCC, we primarily use Bugzilla keywords when they are available and sufficiently descriptive; otherwise, we consult the bug description and developer discussion. For LLVM, we determine the failure type from the behavior described in the corresponding issue report. We then normalize equivalent behaviors into the categories used in our analysis.

For GCC, \textit{wrong code} denotes cases in which compilation completes but the generated program behaves incorrectly, while an \textit{internal compiler error} (ICE) denotes an internal compiler failure that terminates compilation. We also use \textit{runtime failure} for cases in which compilation completes but the generated program subsequently fails during execution, including runtime crashes.

In terms of LLVM, we distinguish several compiler side failure categories, including \textit{assertion failure}, \textit{compiler crash}, \textit{compiler hang}, and \textit{invalid IR}. A compiler crash denotes cases in which Clang or an LLVM tool terminates unexpectedly during compilation or optimization; LLVM segmentation faults are included in this category. A compiler hang denotes cases in which compilation or optimization does not terminate, while invalid IR denotes cases in which an optimization produces invalid LLVM intermediate representation.

The two compilers therefore use failure categories at different levels of granularity. GCC groups many compiler side failures under ICE, whereas LLVM records several more specific outcomes. We therefore analyze the failure type distributions within each compiler rather than directly matching individual categories across GCC and LLVM.

Table~\ref{tab:failure-types} lists the five most frequent failure types for the two compilers. The percentages are calculated over all 196 GCC optimization bugs and 296 LLVM optimization bugs, including less frequent categories not shown in the table. \texttt{Wrong code} is the most frequent failure type in both compilers, accounting for 56.6\% of GCC bugs and 50.7\% of LLVM bugs. This is the clearest common pattern across the two datasets, in which approximately half of the observed optimization bugs allow compilation to complete but result in incorrect program behavior.

\begin{table}[t!]
    \centering
    \captionsetup{skip=2pt}
    \caption{Five most frequent failure types among GCC and LLVM optimization bugs.}
    \label{tab:failure-types}

    \small
    \setlength{\tabcolsep}{10pt}
    \renewcommand{\arraystretch}{1.1}

    \begin{tabular}{c | l c | l c}
        \hline
         &
        GCC ($n=196$) &
        Percentage &
        LLVM ($n=296$) &
        Percentage \\
        \hline

        1  & \textbf{Wrong code}
           & \textbf{56.6\%}
           & \textbf{Wrong code}
           & \textbf{50.7\%} \\

        2  & ICE
           & 31.6\%
           & Assertion failure
           & 22.3\% \\

        3  & Compile-time-hog
           & 4.1\%
           & Compiler crash
           & 11.2\% \\

        4  & Runtime failure
           & 2.0\%
           & Compiler hang
           & 4.7\% \\

        5  & Wrong diagnostic
           & 2.0\%
           & Invalid IR
           & 3.7\% \\
           
        \hline
    \end{tabular}
    \vspace{-5mm}
\end{table}

On the other hand, LLVM failures are distributed across a larger number of categories. \texttt{Assertion failure} is the second largest category at 22.3\%, followed by \texttt{compiler crash} at 11.2\%, \texttt{compiler hang} at 4.7\%, and \texttt{invalid IR} at 3.7\%. Wrong code and assertion failure together account for 73.0\% of LLVM bugs, substantially less than the 88.2\% covered by the two largest GCC categories. Several additional compiler-side manifestations therefore contribute nontrivial portions of the LLVM dataset.


\subsection{Affected Compiler Components}\label{sec:affected-components}

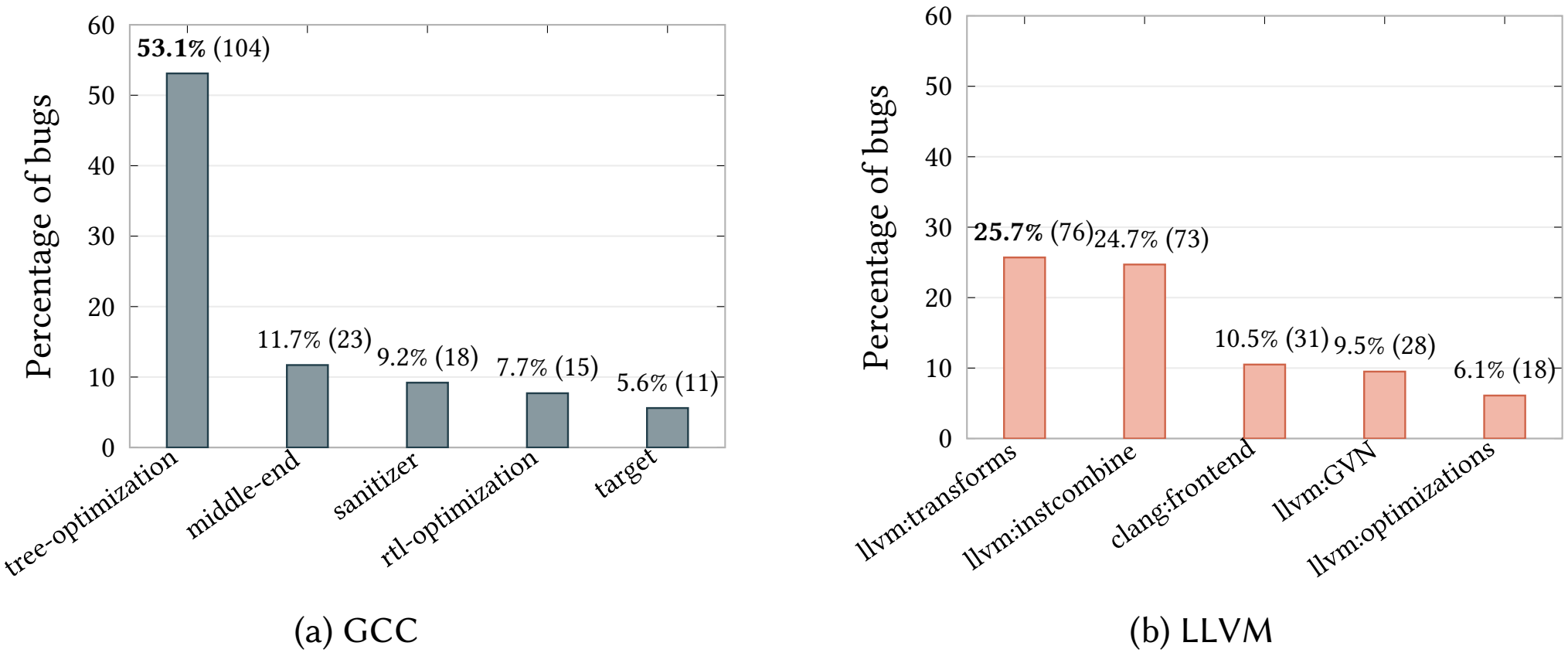
\begin{figure}[t!]
    \centering

    \begin{subfigure}[t]{0.48\linewidth}
        \centering
        \begin{tikzpicture}
        \begin{axis}[
            rqaxis,
            ybar,
            width=\linewidth,
            height=5.2cm,
            ymin=0,
            ymax=60,
            ytick={0,10,20,30,40,50,60},
            ylabel={Percentage of bugs},
            symbolic x coords={
                tree-optimization,
                middle-end,
                sanitizer,
                rtl-optimization,
                target
            },
            xtick=data,
            xticklabels={
                tree-optimization,
                middle-end,
                sanitizer,
                rtl-optimization,
                target
            },
            xticklabel style={
                font=\scriptsize,
                rotate=35,
                anchor=east,
                align=right
            },
            yticklabel style={
                font=\scriptsize
            },
            tick align=inside,
            major tick length=2pt,
            bar width=10pt,
            enlarge x limits=0.12,
            ymajorgrids=true,
            xmajorgrids=false,
            grid style={
                solid,
                gray!15
            },
            axis line style={gray!60},
            point meta=explicit symbolic,
            nodes near coords={\pgfplotspointmeta},
            every node near coord/.append style={
                font=\scriptsize,
                rotate=0,
                anchor=west,
                xshift=-16pt,
                yshift=6pt,
                text=black
            }
        ]

        \addplot[
            fill=GCCColor!55!white,
            draw=GCCColor!90!black,
            line width=0.45pt
        ] coordinates {
            (tree-optimization,53.1) [{\textbf{53.1\%} (104)}]
            (middle-end,11.7) [{11.7\% (23)}]
            (sanitizer,9.2) [{9.2\% (18)}]
            (rtl-optimization,7.7) [{7.7\% (15)}]
            (target,5.6) [{5.6\% (11)}]
        };

        \end{axis}
        \end{tikzpicture}

        \captionsetup{skip=2pt}
        \caption{GCC}
        \label{fig:gcc-components}
    \end{subfigure}
    \hfill
    \begin{subfigure}[t]{0.48\linewidth}
        \centering
        \begin{tikzpicture}
        \begin{axis}[
            rqaxis,
            ybar,
            width=\linewidth,
            height=5.2cm,
            ymin=0,
            ymax=60,
            ytick={0,10,20,30,40,50,60},
            ylabel={Percentage of bugs},
            symbolic x coords={
                llvm:transforms,
                llvm:instcombine,
                clang:frontend,
                llvm:GVN,
                llvm:optimizations
            },
            xtick=data,
            xticklabels={
                llvm:transforms,
                llvm:instcombine,
                clang:frontend,
                llvm:GVN,
                llvm:optimizations
            },
            xticklabel style={
                font=\scriptsize,
                rotate=35,
                anchor=east,
                align=right
            },
            yticklabel style={
                font=\scriptsize
            },
            tick align=inside,
            major tick length=2pt,
            bar width=10pt,
            enlarge x limits=0.12,
            ymajorgrids=true,
            xmajorgrids=false,
            grid style={
                solid,
                gray!15
            },
            axis line style={gray!60},
            point meta=explicit symbolic,
            nodes near coords={\pgfplotspointmeta},
            every node near coord/.append style={
                font=\scriptsize,
                rotate=0,
                anchor=west,
                xshift=-16pt,
                yshift=6pt,
                text=black
            }
        ]

        \addplot[
            fill=LLVMColor!50!white,
            draw=LLVMColor!90!black,
            line width=0.45pt
        ] coordinates {
            (llvm:transforms,25.7) [{\textbf{25.7\%} (76)}]
            (llvm:instcombine,24.7) [{24.7\% (73)}]
            (clang:frontend,10.5) [{10.5\% (31)}]
            (llvm:GVN,9.5) [{9.5\% (28)}]
            (llvm:optimizations,6.1) [{6.1\% (18)}]
        };

        \end{axis}
        \end{tikzpicture}

        \captionsetup{skip=2pt}
        \caption{LLVM}
        \label{fig:llvm-components}
    \end{subfigure}

    \captionsetup{skip=2pt}
    \caption{Distribution of optimization bugs across the five most frequent compiler components.}
    \label{fig:affected-components}
\end{figure}

We next study the compiler components associated with optimization bugs in GCC and LLVM. Component information provides a coarse-grained view of where the reported optimization bugs are concentrated within each compiler infrastructure. We use the official component field or labels from the corresponding GCC and LLVM bug repositories. Since the two compilers use different component organizations and naming schemes, we retain their original labels and analyze the distributions separately.
Figure~\ref{fig:affected-components} shows the five most frequent components for GCC and LLVM. The percentages are calculated over all 196 GCC and 296 LLVM optimization bugs. These five components account for 171 GCC bugs (87.2\%) and 226 LLVM bugs (76.4\%), showing that the observed bugs are concentrated in a relatively small number of components in both compilers.

As shown in Figure~\ref{fig:affected-components}(a), \texttt{tree-optimization} is the dominant component in GCC, with 104 of the 196 bugs (53.1\%). This is more than four times the number assigned to \texttt{middle-end}, the second largest component with 23 bugs (11.7\%). The \texttt{sanitizer} component contains 18 bugs (9.2\%), followed by \texttt{rtl-optimization} with 15 bugs (7.7\%) and \texttt{target} with 11 bugs (5.6\%). The remaining 25 bugs (12.8\%) are distributed across the C and C++ front ends, interprocedural analysis, debug information, inline assembly, link-time optimization, and other less frequent components. 
This pattern is also consistent with finding from Sun et al.~\cite{Sun2016BugsStudy}, which demonstrates a high concentration of GCC bugs in \texttt{tree-optimization}. Our results show a similar concentration specifically among optimization bugs.

According to Figure~\ref{fig:affected-components}(b), LLVM affected components show a different distribution. The two largest components are \texttt{llvm:transforms}, with 76 bugs (25.7\%), and \texttt{llvm:instcombine}, with 73 bugs (24.7\%). Together, they account for 149 bugs, or 50.3\% of the LLVM dataset. The next three components are \texttt{clang:frontend} with 31 bugs (10.5\%), \texttt{llvm:GVN} with 28 bugs (9.5\%), and \texttt{llvm:optimizations} with 18 bugs (6.1\%). 
Outside the five components shown in the figure, the x86 backend contains 11 bugs, LLVM code generation contains 10, and SLP vectorization contains 10. The remaining 39 bugs (13.2\%) are distributed across other LLVM and Clang components.

The two compilers therefore differ mainly in how strongly their bugs are concentrated in the leading components. In GCC, a single component accounts for 53.1\% of all optimization bugs. LLVM reaches a similar share only when its two largest components are combined. The five most frequent components also cover a larger portion of the GCC dataset than the LLVM dataset, at 87.2\% compared with 76.4\%. The GCC distribution is therefore more concentrated in its leading component, while LLVM bugs are spread across a broader set of components.


\subsection{Optimization Passes and Modules}
\label{sec:passes-contexts}
We further characterize the optimization passes and modules associated with the collected bugs. Compared with compiler components, pass and module information provides a finer-grained view of the compiler processing involved in reported optimization failures. 
The official repository fields do not always identify a specific pass or module, particularly for GCC. When a specific pass or module is explicitly available, we record it directly. Otherwise, we use GPT-4o to analyze the available repository evidence, including developer comments, patch descriptions, issue titles, optimization settings, and reported behavior, and identify the most relevant pass or module. 
We then manually verify whether the selected pass or module is consistent with the reported behavior. When the evidence does not support a specific pass, we retain the most specific module supported by the report. Using this procedure, we assign one pass or module to each bug.

Across the 196 GCC optimization bugs, we identify 142 distinct pass or module labels. The five most frequent entries account for 42 bugs, or 21.4\% of the GCC dataset. Value range propagation and \texttt{match.pd} are the most frequent entries, with ten bugs each (5.1\%). They are followed by Undefined Behavior (UB) Sanitizer with nine bugs (4.6\%), \texttt{tree-vect-loop} with seven bugs (3.6\%), and \texttt{tree-vect-slp} with six bugs (3.1\%). 
Among these entries, value range propagation, \textit{tree-vect-loop}, and \textit{tree-vect-slp} are optimization passes, while \textit{match.pd} and UB Sanitizer are modules.
The large number of distinct labels and the limited coverage of the top five entries show that the GCC bugs are distributed across many different passes and modules rather than concentrated in a small number of entries.

\colorlet{GCCHeatColor}{FSEColor3}   
\colorlet{LLVMHeatColor}{FSEColor7}  
\begin{figure}[t!]
    \centering
    \begin{subfigure}[t]{0.48\textwidth}
        \vspace{0pt}
        \centering

        \hspace*{-0.3cm}
        \begin{tikzpicture}[
            cell/.style={
                minimum width=0.95cm,
                minimum height=0.55cm,
                draw=black!35,
                font=\footnotesize,
                align=center
            },
            rowlabel/.style={
                anchor=east,
                font=\scriptsize,
                align=right
            },
            collabel/.style={
                font=\scriptsize,
                align=center
            }
        ]
        \node[collabel] at (0.475,0.5) {Wrong\\code};
        \node[collabel] at (1.425,0.5) {ICE};
        \node[collabel] at (2.375,0.5) {Compile\\time hog};
        \node[collabel] at (3.325,0.5) {Runtime\\failure};
        \node[collabel] at (4.275,0.5) {Other};
        \node[rowlabel] at (-0.15,-0.275)
            {value-range\\propagation};

        \node[rowlabel] at (-0.15,-0.825)
            {match.pd};

        \node[rowlabel] at (-0.15,-1.375)
            {UB Sanitizer};

        \node[rowlabel] at (-0.15,-1.925)
            {tree-vect-loop};

        \node[rowlabel] at (-0.15,-2.475)
            {tree-vect-slp};

        \node[cell,fill=GCCHeatColor!75!white]
            at (0.475,-0.275) {8};

        \node[cell,fill=GCCHeatColor!25!white]
            at (1.425,-0.275) {2};

        \node[cell,fill=white]
            at (2.375,-0.275) {0};

        \node[cell,fill=white]
            at (3.325,-0.275) {0};

        \node[cell,fill=white]
            at (4.275,-0.275) {0};

        \node[cell,fill=GCCHeatColor!90!white,text=white]
            at (0.475,-0.825) {9};

        \node[cell,fill=GCCHeatColor!15!white]
            at (1.425,-0.825) {1};

        \node[cell,fill=white]
            at (2.375,-0.825) {0};

        \node[cell,fill=white]
            at (3.325,-0.825) {0};

        \node[cell,fill=white]
            at (4.275,-0.825) {0};

        \node[cell,fill=GCCHeatColor!60!white]
            at (0.475,-1.375) {6};

        \node[cell,fill=GCCHeatColor!35!white]
            at (1.425,-1.375) {3};

        \node[cell,fill=white]
            at (2.375,-1.375) {0};

        \node[cell,fill=white]
            at (3.325,-1.375) {0};

        \node[cell,fill=white]
            at (4.275,-1.375) {0};

        \node[cell,fill=GCCHeatColor!25!white]
            at (0.475,-1.925) {2};

        \node[cell,fill=GCCHeatColor!45!white]
            at (1.425,-1.925) {4};

        \node[cell,fill=GCCHeatColor!15!white]
            at (2.375,-1.925) {1};

        \node[cell,fill=white]
            at (3.325,-1.925) {0};

        \node[cell,fill=white]
            at (4.275,-1.925) {0};

        \node[cell,fill=GCCHeatColor!45!white]
            at (0.475,-2.475) {4};

        \node[cell,fill=GCCHeatColor!25!white]
            at (1.425,-2.475) {2};

        \node[cell,fill=white]
            at (2.375,-2.475) {0};

        \node[cell,fill=white]
            at (3.325,-2.475) {0};

        \node[cell,fill=white]
            at (4.275,-2.475) {0};

        \end{tikzpicture}

        \caption{GCC}
        \label{fig:gcc-pass-failure}
    \end{subfigure}
    \begin{subfigure}[t]{0.48\textwidth}
    \vspace{0pt}
    \centering
    \resizebox{\linewidth}{!}{%
        \begin{tikzpicture}[
            cell/.style={
                minimum width=1.00cm,
                minimum height=0.55cm,
                draw=black!35,
                font=\footnotesize,
                align=center
            },
            rowlabel/.style={
                anchor=east,
                font=\scriptsize,
                align=right
            },
            collabel/.style={
                font=\scriptsize,
                align=center
            }
        ]
    
        \node[collabel] at (0.5,0.5) {Wrong\\code};
        \node[collabel] at (1.5,0.5) {Assertion};
        \node[collabel] at (2.5,0.5) {Compiler\\crash};
        \node[collabel] at (3.5,0.5) {Compiler\\hang};
        \node[collabel] at (4.5,0.5) {Other};
    
        \node[rowlabel] at (-0.15,-0.275) {InstCombine};
        \node[rowlabel] at (-0.15,-0.825) {Clang frontend};
        \node[rowlabel] at (-0.15,-1.375) {GVN};
        \node[rowlabel] at (-0.15,-1.925) {SROA};
        \node[rowlabel] at (-0.15,-2.475) {NewGVN};
    
        \node[cell,fill=LLVMHeatColor!95!white,text=white]
            at (0.5,-0.275) {46};
        \node[cell,fill=LLVMHeatColor!35!white]
            at (1.5,-0.275) {6};
        \node[cell,fill=white]
            at (2.5,-0.275) {0};
        \node[cell,fill=LLVMHeatColor!35!white]
            at (3.5,-0.275) {6};
        \node[cell,fill=LLVMHeatColor!15!white]
            at (4.5,-0.275) {1};
    
        \node[cell,fill=LLVMHeatColor!65!white]
            at (0.5,-0.825) {21};
        \node[cell,fill=white]
            at (1.5,-0.825) {0};
        \node[cell,fill=white]
            at (2.5,-0.825) {0};
        \node[cell,fill=LLVMHeatColor!15!white]
            at (3.5,-0.825) {1};
        \node[cell,fill=LLVMHeatColor!25!white]
            at (4.5,-0.825) {4};
    
        \node[cell,fill=LLVMHeatColor!50!white]
            at (0.5,-1.375) {13};
        \node[cell,fill=LLVMHeatColor!15!white]
            at (1.5,-1.375) {1};
        \node[cell,fill=LLVMHeatColor!15!white]
            at (2.5,-1.375) {1};
        \node[cell,fill=LLVMHeatColor!20!white]
            at (3.5,-1.375) {2};
        \node[cell,fill=LLVMHeatColor!15!white]
            at (4.5,-1.375) {1};
    
        \node[cell,fill=LLVMHeatColor!15!white]
            at (0.5,-1.925) {1};
        \node[cell,fill=LLVMHeatColor!20!white]
            at (1.5,-1.925) {2};
        \node[cell,fill=LLVMHeatColor!15!white]
            at (2.5,-1.925) {1};
        \node[cell,fill=white]
            at (3.5,-1.925) {0};
        \node[cell,fill=LLVMHeatColor!38!white]
            at (4.5,-1.925) {7};
    
        \node[cell,fill=LLVMHeatColor!35!white]
            at (0.5,-2.475) {6};
        \node[cell,fill=LLVMHeatColor!20!white]
            at (1.5,-2.475) {2};
        \node[cell,fill=white]
            at (2.5,-2.475) {0};
        \node[cell,fill=LLVMHeatColor!15!white]
            at (3.5,-2.475) {1};
        \node[cell,fill=LLVMHeatColor!20!white]
            at (4.5,-2.475) {2};
    
        \end{tikzpicture}
    }
    \caption{LLVM}
    \label{fig:llvm-pass-failure}
    \end{subfigure}

    \captionsetup{skip=2pt}
    \caption{Failure types for the five most frequent optimization passes/modules in GCC and LLVM.}
    \label{fig:passes-contexts}
    \vspace{-5mm}
\end{figure}

Figure~\ref{fig:passes-contexts}(a) also shows that the dominant failure type differs across these frequently recorded GCC entries. Value range propagation and \texttt{match.pd} are dominated by wrong-code bugs, accounting for eight of ten and nine of ten cases, respectively. UB Sanitizer also contains more wrong-code bugs than ICEs. In contrast, \texttt{tree-vect-loop} is dominated by ICEs, with four of its seven bugs falling into this category. These differences indicate that frequently involved GCC passes and modules do not exhibit the same failure profile.

LLVM presents a more concentrated pass/module distribution. Across the 296 optimization bugs, we identify 83 distinct pass or module labels. The five most frequent entries account for 125 bugs, or 42.2\% of the LLVM dataset. \texttt{InstCombine} is the most frequent entry by a substantial margin, with 59 bugs (19.9\%). It is followed by Clang frontend with 26 bugs (8.8\%), \texttt{GVN} with 18 bugs (6.1\%), and \texttt{SROA} and \texttt{NewGVN} with 11 bugs each (3.7\%).
Among these entries, \textit{InstCombine}, GVN, SROA, and NewGVN are optimization passes, while the Cland frontend is a module.

As displayed in Figure~\ref{fig:passes-contexts}(b), several of these LLVM entries are dominated by wrong-code failures. Wrong code accounts for 46 of the 59 \texttt{InstCombine} bugs, 21 of the 26 Clang frontend bugs, and 13 of the 18 \texttt{GVN} bugs. \texttt{SROA} shows a different failure profile, with six of its 11 bugs producing invalid IR and only one producing wrong code. \texttt{NewGVN} has a more mixed distribution, even though wrong code remains its largest category.

The main difference across two compilers lies in the concentration of pass/module associations. GCC contains more distinct labels and its five most frequent entries cover only 21.4\% of the dataset, whereas the five most frequent LLVM entries cover 42.2\%. \texttt{InstCombine} alone accounts for nearly one fifth of the LLVM bugs, while no GCC pass or module exceeds 5.1\%. It indicates that the collected GCC optimization bugs are distributed across a broader set of passes and modules, while the LLVM bugs are more concentrated in a smaller number of frequently associated entries.

In short, optimization bugs are associated with a wide range of passes and modules in both compilers, while their distributions differ. GCC bugs are spread across many distinct entries, while LLVM shows stronger concentration in a smaller set of frequently associated passes and modules. The major failure type also varies across individual passes, showing that frequently involved compiler processes can exhibit different failure profiles.


\subsection{Root Cause Availability}
\label{sec:root-cause}
We next check the availability of root cause information for the collected optimization bugs. The analysis captures how much explanation is available in the compiler repositories for why a reported failure occurs. 
We classify root cause information into three categories according to how the cause is supported by the available repository evidence. A root cause is \emph{reported} when the repository explicitly identifies the cause through developer discussion, diagnosis, or the corresponding fix. 
When no explicit root cause is reported, we use GPT-4o to analyze developer comments, patch descriptions, optimization settings, and reported behavior. A root cause is \emph{inferred} when this analysis identifies a likely cause that is supported by the available repository evidence.
This category represents our analytical interpretation of repository evidence rather than an explicitly reported developer diagnosis.
When the available information does not support such an inference, the root cause is recorded as \emph{unknown}.

\begin{table}[t!]
    \centering
    \captionsetup{skip=2pt}
    \caption{Root cause availability for GCC and LLVM optimization bugs.}
    \label{tab:root-cause-availability}
    \setlength{\tabcolsep}{12pt}
    \begin{tabular}{@{}lcc@{}}
        \toprule
        Root Cause Availability &
        GCC ($n=196$) &
        LLVM ($n=296$) \\
        \midrule
        Reported & 108 (55.1\%) & 43 (14.5\%) \\
        Inferred & 88 (44.9\%)  & 235 (79.4\%) \\
        Unknown  & 0 (0.0\%)   & 18 (6.1\%) \\
        \bottomrule
    \end{tabular}
    \vspace{-3mm}
\end{table}

Table~\ref{tab:root-cause-availability} shows a substantial difference between GCC and LLVM in how root-cause information is available. For GCC, 108 of the 196 optimization bugs (55.1\%) contain an explicitly reported root cause, while the remaining 88 bugs (44.9\%) contain sufficient discussion for us to infer a likely cause. No GCC bugs in our dataset remain in the unknown category.

On the other hand, LLVM shows a different pattern. Only 43 of the 296 optimization bugs (14.5\%) contain an explicitly reported root cause. For 235 bugs (79.4\%), the likely cause is inferred from the available discussion, while 18 bugs (6.1\%) remain unknown. Thus, root-cause analysis for LLVM relies much more heavily on inference from repository evidence than it does for GCC.

Across the two compilers, the clearest contrast lies in explicitly reported root causes. More than half of the GCC bugs contain an explicit root cause explanation, compared with 14.5\% of the LLVM bugs, a difference of 40.6 percentage points. Conversely, inferred causes account for nearly four fifths of the LLVM dataset but less than half of the GCC dataset. Thus, explicit root cause information is substantially more common among the collected GCC reports, while our analysis of LLVM relies more heavily on interpreting repository discussions, patches, and related evidence.


\subsection{Bug Fixing Characteristics}\label{sec:bug-fixing}

We finally investigate the fix status and fixing period of the collected optimization bugs. 
We distinguish bugs that are \textit{fully fixed}, \textit{partially fixed}, and \textit{not fixed} based on the repository records. 
The \textit{not-fixed} category includes both reports that remain open and closed without a separate fix, such as duplicates, invalid reports, and cases marked as not planned. 
For fully fixed bugs, we analyze the fixing period, defined in Section~\ref{sec:data-extract} as the number of days between the initial bug report and the corresponding fix commit.

For GCC, Table~\ref{tab:fixing-characteristics}(a) shows that most optimization bugs in both compilers are fully fixed. Among the 196 GCC bugs, 147 (75.0\%) are fully fixed and one (0.5\%) is partially fixed, while 48 bugs (24.5\%) are classified as not fixed. Of these 48 reports, 21 remain open, 22 were closed as duplicates, and five were closed as invalid. 
Among the 296 LLVM bugs, 205 (69.3\%) are fully fixed, while 91 bugs (30.7\%) are classified as not fixed. These include 47 open reports, 32 duplicates, seven cases marked as not planned, four with other closed statuses, and one invalid report. 

In terms of LLVM, Table~\ref{tab:fixing-characteristics}(b) summarizes the fixing periods of the fully fixed bugs. GCC has a median fixing period of 12 days, compared with 16 days for LLVM. The interquartile ranges are 2 -- 77.5 days for GCC and 0 -- 198 days for LLVM, showing a wider spread among the LLVM cases. Immediate fixes account for 35 GCC bugs (23.8\%) and 54 LLVM bugs (26.3\%). Within 30 days of the initial report, 88 GCC bugs (59.9\%) and 124 LLVM bugs (60.5\%) have been fixed, indicating very similar early fixing patterns.
\begin{table}[t!]
    \centering
    \caption{Bug fixing characteristics of GCC and LLVM optimization bugs.}
    \label{tab:fixing-characteristics}

    \small
    \setlength{\tabcolsep}{6pt}
    \vspace{-2mm}
    \begin{minipage}[t]{0.48\linewidth}
        \centering
        \textit{(a) Fixing status}\\[4pt]

        \begin{threeparttable}
        \begin{tabular}{@{}lrr@{}}
            \toprule
            Characteristic & GCC & LLVM \\
            \midrule

            Fully fixed
                & 147 (75.0\%)
                & 205 (69.3\%) \\

            Partially fixed
                & 1 (0.5\%)
                & 0 (0.0\%) \\

            Not fixed
                & 48 (24.5\%)
                & 91 (30.7\%) \\

            \quad Open
                & 21 (10.7\%)
                & 47 (15.9\%) \\

            \quad Duplicate
                & 22 (11.2\%)
                & 32 (10.8\%) \\

            \quad Invalid
                & 5 (2.6\%)
                & 1 (0.3\%) \\

            \quad Not planned
                & 0 (0.0\%)
                & 7 (2.4\%) \\

            \quad Other closed
                & 0 (0.0\%)
                & 4 (1.4\%) \\

            \bottomrule
        \end{tabular}
        \end{threeparttable}
    \end{minipage}
    \hfill
    \begin{minipage}[t]{0.48\linewidth}
        \centering
        \textit{(b) Fixing time}\\[4pt]

        \begin{threeparttable}
        \begin{tabular}{@{}lrr@{}}
            \toprule
            Characteristic & GCC & LLVM \\
            \midrule

            Immediate
                & 35 (23.8\%)
                & 54 (26.3\%) \\

            Median
                & 12 days
                & 16 days \\

            Interquartile range
                & 2--77.5 days
                & 0--198 days \\
            \hline
            Fixed $\leq$ 30 days
                & 88 (59.9\%)
                & 124 (60.5\%) \\

            Fixed $\leq$ 90 days
                & 115 (78.2\%)
                & 140 (68.3\%) \\

            Fixed $\leq$ 365 days
                & 134 (91.2\%)
                & 166 (81.0\%) \\

            $\geq$ 365 days
                & 13 (8.8\%)
                & 39 (19.0\%) \\
            \hline
            Longest fixing period
                & 2,289 days
                & 2,230 days \\

            \bottomrule
        \end{tabular}
        \end{threeparttable}
    \end{minipage}
\end{table}

\begin{figure}[t!]
    \centering
    \captionsetup{skip=2pt}
    \includegraphics[width=0.8\linewidth]{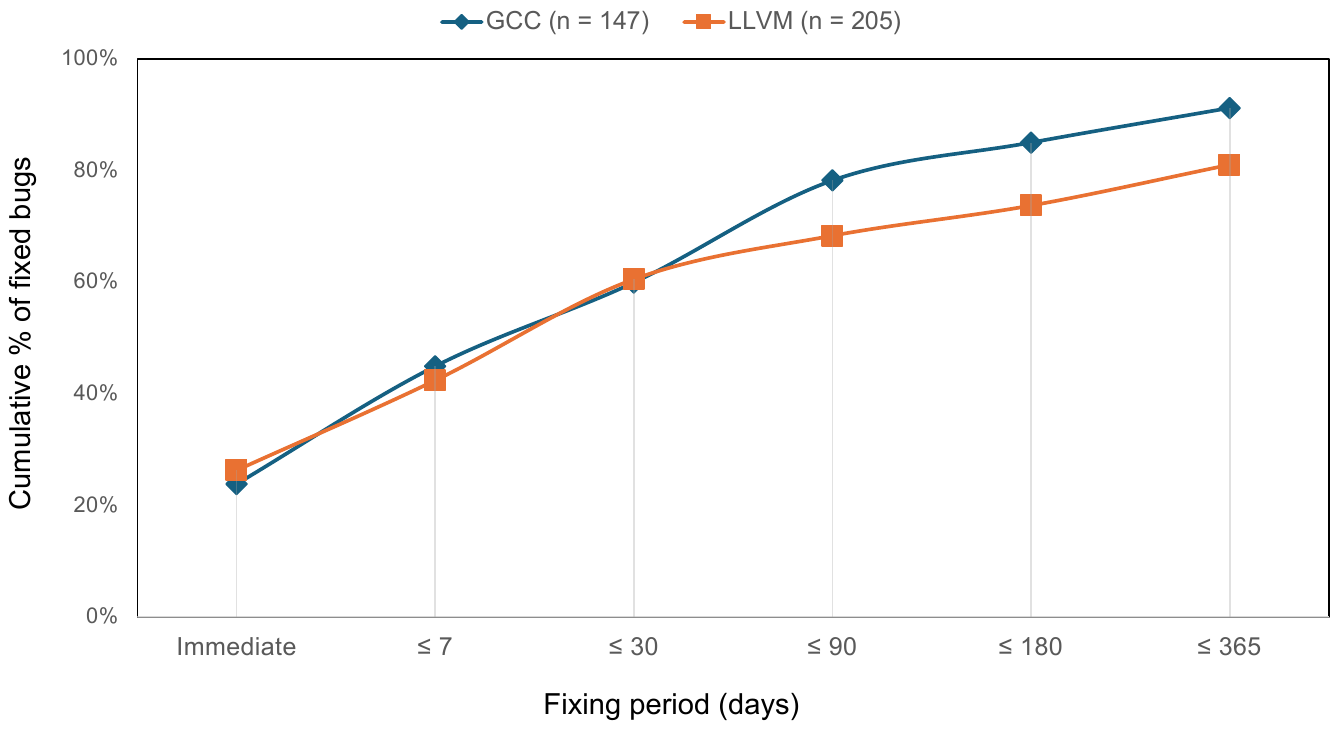}
    \caption{Cumulative fixing time for fully fixed GCC and LLVM optimization bugs.}
    \label{fig:fixing-time}
\end{figure}

The distributions begin to diverge after the first month. As shown in Figure~\ref{fig:fixing-time}, 78.2\% of the fully fixed GCC bugs have a fixing period of at most 90 days, compared with 68.3\% for LLVM. At 180 days, the cumulative percentages are 85.0\% and 73.7\%, respectively, and at one year they reach 91.2\% and 81.0\%. Correspondingly, 13 GCC bugs (8.8\%) and 39 LLVM bugs (19.0\%) have fixing periods longer than one year. The longest recorded fixing periods are 2,289 days for GCC and 2,230 days for LLVM. The main difference between the two distributions therefore appears after the first month, when LLVM shows a larger proportion of bugs with longer fixing periods.

Moreover, fix status varies across major failure types. For GCC, 90 of the 111 wrong-code bugs (81.1\%) and 49 of the 62 ICEs (79.0\%) are fully fixed. 
LLVM shows a similar fully fixed proportion for wrong-code bugs, with 121 of 150 cases (80.7\%), but lower proportions for several compiler-side failures. Among assertion failures, 39 of 66 bugs (59.1\%) are fully fixed. Within the broader compiler-crash category, 16 of the 28 cases manifested as segmentation faults (57.1\%) are fully fixed, while only three of the 11 invalid-IR bugs (27.3\%) are fully fixed. These results indicate that the difference in fixing characteristics between GCC and LLVM is not uniform across failure types. Wrong-code bugs have similar fully fixed proportions, whereas several LLVM compiler-side failure types show lower proportions.

Overall, most optimization bugs in both GCC and LLVM are eventually fixed, and their early fixing patterns are similar. The main difference appears among bugs with longer fixing periods, where LLVM has a larger proportion of cases fixed after several months or more. Fix status also varies by failure type, particularly among LLVM compiler-side failures.

\label{sec:rq1-answer}
\begin{tcolorbox}[
  colback=red!5!white,    
  colframe=red!75!black,  
  fonttitle=\bfseries,     
  arc=4pt,                 
  boxrule=1pt,             
]
\textbf{Answer to RQ1:} Optimization bugs in GCC and LLVM share several broad characteristics, with \textbf{\texttt{wrong code}} as the dominant failure type in both compilers. Their distributions differ across compiler structure. GCC bugs are more concentrated at the \textbf{component level}, while LLVM bugs are more concentrated among a smaller set of \textbf{passes and modules}. GCC reports also contain explicit root cause explanations more frequently, whereas root cause characterization for LLVM relies more heavily on inference from repository evidence. LLVM also contains a larger proportion of bugs with longer fixing periods.
\end{tcolorbox}
\section{Availability and Representation of Proofs of Concept}
\label{sec:poc}
In this section, we study the availability and representation of PoCs associated with the optimization bugs in our dataset. An \emph{original PoC} is a downloadable test case available from the corresponding official compiler repository. We first determine whether an original PoC is available for each bug and then analyze how the available PoCs are represented. For GCC bugs without an original PoC, Section~\ref{sec:recover-poc} investigates whether a standalone PoC can be generated from the technical evidence retained in the corresponding bug report and subsequently validated.

\subsection{PoC Availability}

\begin{table}[t!]
    \centering
    \captionsetup{skip=2pt}
    \caption{Availability of original PoCs in the collected GCC and LLVM bugs.}
    \label{tab:poc-availability}
    \small
    \setlength{\tabcolsep}{10pt}
    \begin{tabular}{lccc}
        \toprule
        \textbf{Compiler} &
        \textbf{Analyzed Bugs} &
        \textbf{Original PoC} &
        \textbf{Missing PoC} \\
        \midrule
        GCC
        & 196
        & 64 (32.7\%)
        & 132 (67.3\%) \\

        LLVM
        & 295
        & 295 (100.0\%)
        & 0 (0.0\%) \\

        \midrule
        \textbf{Total}
        & 491
        & 359 (73.1\%)
        & 132 (26.9\%) \\
        \bottomrule
    \end{tabular}
\end{table}
We first determine whether an original PoC is available for each optimization bug. Table~\ref{tab:poc-availability} shows a substantial difference between GCC and LLVM. Among the 196 valid GCC bugs, 64 (32.7\%) provide an original PoC, while the remaining 132 bugs (67.3\%) do not provide one. In contrast, all 295 valid LLVM bugs provide an original PoC. One LLVM report is excluded from the PoC analysis since it does not constitute a usable bug case for artifact analysis. Across the 491 valid bugs from both compilers, 359 (73.1\%) provide an original PoC.

The availability difference has direct consequences for subsequent analysis. Most GCC bugs in our dataset do not preserve an original PoC, whereas every valid LLVM bug does.
The 132 GCC reports without original PoCs nevertheless contain varying amounts of technical information, such as compiler versions, optimization options, failure descriptions, affected components or passes, and developer discussions. Section~\ref{sec:recover-poc} inspects whether this information is sufficient to construct and validate standalone PoCs.

\subsection{PoC Representation}
\label{subsec:poc-representation}

Availability alone does not determine how a PoC can be reused. The program representation also affects the compiler infrastructure and compilation stages required for reproduction and analysis. 
We therefore measure two dimensions of PoC representation. For PoCs available as source code, we record whether the program is written in C or C++. For LLVM, we further distinguish whether a PoC contains source code only, LLVM IR only, or both.
For GCC, we use the complete set of 196 PoCs in our final dataset, consisting of 64 original repository PoCs and 132 reconstructed PoCs described in Section~\ref{sec:poc-generation}. For LLVM, the analysis uses the 295 original PoCs available from the repository. Table~\ref{tab:poc-language} compares the source languages represented in these two sets.
\begin{wraptable}{R}{0.5\textwidth}
    \centering
    \captionsetup{skip=3pt}
    \caption{Source language of PoCs in the final GCC dataset and source-containing original LLVM PoCs.}
    \setlength{\tabcolsep}{10pt}
    \begin{tabular}{lcc}
        \toprule
        Compiler & C & C++ \\
        \midrule
        GCC
        & 94 (48.0\%)
        & 102 (52.0\%) \\
        LLVM
        & 195 (94.7\%)
        & 11 (5.3\%) \\
        \bottomrule
    \end{tabular}
    \label{tab:poc-language}
\end{wraptable}

Table~\ref{tab:poc-language} shows a clear difference in source language between GCC and LLVM. GCC PoCs are nearly evenly divided between C and C++, whereas LLVM source-containing PoCs are predominantly written in C. A C-only analysis would therefore exclude 52.0\% of the GCC PoCs but only 5.3\% of the LLVM source-containing PoCs. As the GCC set includes reconstructed PoCs, this comparison characterizes the language composition of the resulting reusable dataset rather than repository artifact preservation.

Furthermore, previous empirical work has shown that C++ accounts for a substantial portion of compiler bugs~\cite{Sun2016BugsStudy}. However, those studies classify bugs by compiler component rather than by the language of bug-revealing test programs. Compared to those work, our analysis instead captures a different property, which is the source language of reusable PoCs, for examining the optimization bug representation.

LLVM PoCs also differ in the compiler representation at which they are preserved. Table~\ref{tab:llvm-poc-representation} shows that 99 of the 295 PoCs (33.6\%) contain source code only, 107 (36.3\%) contain both source code and LLVM IR, and 89 (30.2\%) contain LLVM IR only. Source code is therefore available for 206 LLVM bugs, while LLVM IR is available for 196.
\begin{wraptable}{R}{0.5\textwidth}
    \centering
    \captionsetup{skip=3pt}
    \caption{Representation of LLVM PoCs.}
    \setlength{\tabcolsep}{12pt}
    \begin{tabular}{lcc}
        \toprule
        Representation & \# & \% \\
        \midrule
        Source only     & 99  & 33.6\% \\
        Source + IR     & 107 & 36.3\% \\
        IR only         & 89  & 30.2\% \\
        \midrule
        Total           & 295 & 100.0\% \\
        \bottomrule
    \end{tabular}
    \label{tab:llvm-poc-representation}
\end{wraptable}

This distinction affects how the PoCs can be reproduced and analyzed because source programs and LLVM IR enter the compilation pipeline at different points. Source programs pass through the compiler front end before reaching optimization, whereas LLVM IR can directly exercise IR optimization and later compilation stages. In particular, an analysis restricted to source programs would exclude the 89 IR only cases, which account for 30.2\% of the LLVM PoCs. Analyses that aim to use the full set of LLVM PoCs therefore need to support both source programs and LLVM IR.

\begin{tcolorbox}[
  colback=red!5!white,    
  colframe=red!75!black,  
  fonttitle=\bfseries,     
  arc=4pt,                 
  boxrule=1pt,             
]
\textbf{Answer to RQ2:} PoC availability and representation \textbf{differ} substantially between GCC and LLVM. GCC primarily faces \textbf{missing original PoCs}, while LLVM PoCs are widely available but span both \textbf{source-level} and \textbf{IR-level representations}. 
\end{tcolorbox}

\section{Generation and Validation of Missing Proofs of Concept} \label{sec:recover-poc}

Section~\ref{sec:poc} shows that 132 of the 196 GCC optimization bugs do not provide an original PoC in the compiler repository. 
These bug reports may nevertheless retain technical evidence in their descriptions and discussions, including source code, code fragments, compiler configurations, observed outputs, and developer analyses. 
We therefore investigate whether standalone PoCs can be generated from this retained evidence. 
Our analysis separates PoC generation from validation since generating a compilable program alone does not establish that the reported compiler failure has been reproduced.
\textbf{Generation} produces a standalone test program and the corresponding compilation command from the available repository evidence. 
\textbf{Validation} determines whether the generated program reproduces the reported failure behavior under the specified compiler version and optimization settings.

\subsection{PoC Generation} \label{sec:poc-generation}

For the 132 GCC bugs without an original PoC in the compiler repository, we generate standalone PoCs from the technical evidence retained in their Bugzilla reports. 
The available evidence is heterogeneous and may include source code embedded in the report, partial code fragments, compiler configurations, execution outputs, and developer discussions.
Among these 132 bugs, 122 (92.4\%) retain inline source evidence in the corresponding Bugzilla reports, while the remaining 10 (7.6\%) provide only partial source test cases that require additional program context to form a standalone PoC.
This distribution indicates that PoC generation primarily involves converting embedded or incomplete source evidence into a standalone test program rather than generating a test case without any source-level guidance.

\begin{wrapfigure}{r}{0.5\linewidth}
    \centering
    \includegraphics[width=0.85\linewidth]{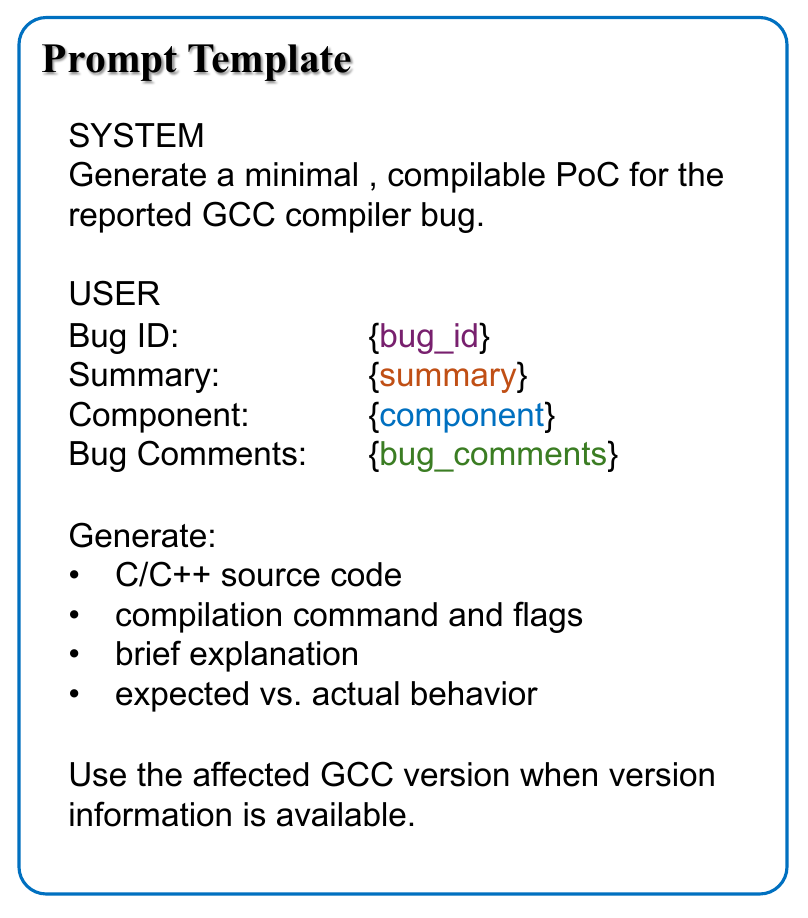}
    \captionsetup{skip=2pt}
    \caption{Structure of the prompt template for AI-assisted PoC generation. Braced fields are populated with information extracted from each GCC bug report.}
    \label{fig:poc-prompt}
\end{wrapfigure}

We implemented the process using the GCC Bugzilla collection and PoC generation scripts included with our dataset.
For each bug, the collection script retrieves the Bugzilla metadata and discussion history.
The generation script then extracts the bug identifier, summary, compiler component, and reporter and developer comments as input to the language model.
The script retrieves up to 15 Bugzilla comments and uses the first 10 non-empty comments for generation to balance the amount of technical context with noise from lengthy or repetitive discussion threads.

We use GPT-4o through the OpenAI API to generate one candidate PoC for each bug.
Each generation is performed once, without iterative regeneration based on subsequent validation results.
The generated source code and compilation commands are retained without manual modification before validation.
The model receives the Bugzilla evidence and is instructed to produce complete C or C++ source code, the compilation command required to trigger the reported behavior, a brief explanation of the failure, and the expected and observed behavior when this information is available in the report.
Generation uses a temperature of 0.2 to reduce output variability and favor more consistent code generation, with a maximum output length of 1,500 tokens. 

Figure~\ref{fig:poc-prompt} presents the structure of our prompt used for PoC generation.
The generated response is parsed into the source program, compilation command, and explanatory information.
The source program and compilation command are stored with the corresponding GCC bug identifier to support subsequent validation against the original report.

\subsection{PoC Validation} \label{subsec:poc-validation}
We validate each generated PoC through two complementary steps: manual consistency checking and execution validation. 
The manual consistency check determines whether the generated source program and compilation command faithfully reflect the technical evidence preserved in the corresponding GCC Bugzilla report.
Depending on the information available for a given bug, we compare the generated candidate against the reported triggering construct, compiler version, optimization settings, failure behavior, source fragments, reproduction commands, and relevant developer explanations. 
This step checks whether the generated artifact corresponds to the reported bug and preserves the conditions under which the failure was originally observed. 
However, consistency with the evidence from the repository alone is not sufficient to establish reproducibility, which requires execution under the reported compiler configuration.

We then validate each candidate by compiling and executing it under the compiler version and optimization settings specified in the corresponding bug report. 
Compiler Explorer~\footnote{Compiler Explorer: \url{https://godbolt.org/}} is used as the primary validation environment because it provides direct access to multiple GCC releases without requiring separate local installations. 
When the required version is unavailable on Compiler Explorer, we validate the PoC locally using an existing Docker image when one is available. 
Otherwise, we build the specified GCC version or revision from source and perform the validation in the resulting local environment.
The generated source code and compilation commands are validated without manual modification or iterative repair.

We repeat the validation procedure three times under the same compiler version and optimization settings. For bugs whose validation requires program execution, we execute the generated program after compilation and compare the observed behavior with the corresponding bug report. 
For compiler-side failures that occur during compilation or optimization, such as ICEs or compile-time resource failures, validation is based on the reported compiler behavior without requiring execution of a generated binary.
A candidate is considered \verb|reproducible| only when the observed behavior is consistent across all three validation runs and matches the failure described in the corresponding report.
For wrong-code bugs, this requires the generated program to exhibit the reported incorrect behavior or output difference. 
For other failure manifestations, the observed compiler or program behavior must correspond to the failure described in the report. 
The compiler version, compilation command, and observed result are recorded for each candidate to support independent inspection of the validation outcome.

\begin{table}[t!]
    \centering
    \captionsetup{skip=2pt}
    \caption{Summary of PoC generation and validation for GCC optimization bugs.}
    \label{tab:poc-recovery}
    \setlength{\tabcolsep}{12pt}
    \begin{tabular}{lrr}
        \toprule
        Category & Count & Percentage \\
        \midrule
        GCC optimization bugs               & 196 & 100.0\% \\
        Original PoC available              & 64  & 32.7\% \\
        No origianl PoC available           & 132 & 67.3\% \\
        AI-generated standalone PoC         & 132 & 100.0\%$^{*}$ \\
        Validated as reproducible           & 132 & 100.0\%$^{*}$ \\
        \bottomrule
    \end{tabular}
    \vspace{1mm}
    \begin{minipage}{0.95\columnwidth}
        \centering
        \footnotesize
        $^{*}$Percentage is calculated over the 132 GCC bugs without an original PoC.
    \end{minipage}
    \vspace{-5mm}
\end{table}

\subsection{Generation and Validation Results} 
Table~\ref{tab:poc-recovery} summarizes the generation and validation results for the 196 GCC optimization bugs. 
Among them, 64 bugs provide an original PoC in the compiler repository, while the remaining 132 do not. 
The AI-assisted procedure generates a standalone PoC for all 132 cases in a single generation attempt. 
The generated source programs and compilation commands are retained without manual modification before validation. 
All 132 generated PoCs subsequently reproduce the failure behavior reported in the corresponding Bugzilla entries under the specified compiler versions and optimization settings.

These results show that the technical information preserved in the GCC Bugzilla reports is sufficient to generate an executable standalone PoC for every case in our dataset that lacks an original repository PoC. 
More importantly, successful generation does not merely indicate that the resulting programs compile. 
Each generated PoC also passes the manual consistency check and reproduces the reported failure across three repeated compilation and execution runs under the corresponding compiler configuration.

\begin{tcolorbox}[
  colback=red!5!white,    
  colframe=red!75!black,  
  fonttitle=\bfseries,     
  arc=4pt,                 
  boxrule=1pt,             
]
\textbf{Answer to RQ3:} All 132 GCC optimization bugs without an original repository PoC were \textbf{successfully converted into standalone PoCs} through a single AI-assisted generation attempt. 
Without manual modification, all 132 generated PoCs \textbf{reproduced the reported failure behavior} under the specified compiler versions and optimization settings across three repeated validation runs.
\end{tcolorbox}
\section{Discussion} \label{sec:discussion}
The cross compiler findings suggest several broader implications for how optimization bugs should be tested and reused. A common correctness problem may require similar detection mechanisms across compilers, while the appropriate testing targets depend on compiler specific structures. 
Reusing historical bugs introduces a different challenge because PoCs vary in both availability and representation. 
When original PoCs are missing, AI can assist the reconstructing test programs, shifting more of the reproduction burden toward environment configuration and validation. 
The following subsections discuss these implications in turn.

\subsection{Implications for Optimization Oriented Compiler Testing}
According to the cross-compiler comparison, the concentration of optimization
bugs depends strongly on the level at which the compiler is examined. GCC is
highly concentrated at the component level, with \texttt{tree-optimization}
accounting for more than half of the observed bugs, yet its pass and module
associations are widely dispersed. 
On the other hand, LLVM bugs are less
dominated by a single component, while several passes and modules account for
a substantially larger fraction of the observed failures. Component-level
concentration therefore does not necessarily imply that a small number of
optimization passes provide equally concentrated testing targets. Historical
bug distributions can help identify broad areas for additional testing, while
fine-grained targeting requires evidence at the corresponding compiler level.

This difference also separates two concerns in optimization-oriented testing,
where tests should be directed and how failures should be detected. Target
selection is strongly compiler specific, as reflected by the different
component and pass distributions in GCC and LLVM. In contrast, approximately
half of the optimization bugs in both compilers manifest as wrong code,
indicating a shared need to check the semantics of successfully compiled
programs. Thus, testing mechanisms and semantic oracles may be applicable
across compiler infrastructures, while the components and passes prioritized
for testing need to reflect the organization and historical failure patterns
of the compiler under study.

\subsection{PoCs as Heterogeneous Compiler Testing Artifacts}
The compiler-specific differences previously identified extend beyond the occurrence of optimization bugs to the reproduction and reuse of such bugs. 
In particular, PoC availability and PoC representation capture two different constraints. 
GCC primarily exhibits an availability problem, since most of its optimization bugs do not provide an original PoC. 
Instead, all LLVM valid bugs provide an original PoC, yet these PoCs span source code, LLVM IR, or both, with 30.2\% available only as IR. Thus, the presence of a PoC does not imply that compiler bugs can be reproduced or analyzed through a common test format. Reproducibility depends not only on whether a test case is available, but also on the representation through which the failure is exposed. 

Moreover, this distinction has a direct implication for empirical compiler bug datasets. 
Restricting analysis to a single representation can systematically change the set of bugs that remains observable. 
A source-only analysis, for example, would exclude the LLVM IR-only cases, while a C-only analysis would omit more than half of the GCC PoCs in our final dataset since the complete GCC PoC set is nearly evenly divided between C and C++.
Normalizing heterogeneous PoCs into a single representation may also change the compilation stages exercised by the original test, since source programs traverse the front end whereas LLVM IR enters later in the pipeline. 
Compiler bug datasets should therefore preserve the original representation and language of PoCs rather than treating them as interchangeable test programs. It preserves not only the test case itself, but also the context in which the optimization failure was originally exposed. 

\subsection{AI-Assisted Reproduction of Compiler Optimization Bugs}
The missing GCC original PoCs provide a useful view of where AI can contribute to compiler optimization bug reproduction. In our study, the language model generated a standalone source program and compilation command for all 132 GCC bugs without an original PoC, and each generated PoC was subsequently validated without manual modification. 
For these cases, reconstructing the test program itself was therefore not the main obstacle. AI was effective at converting fragmented repository information, such as code snippets, compiler flags, observed outputs, and developer discussions, into an executable form that could be checked against the reported failure.

The remaining difficulty lies in reproducing the compiler environment in which the failure occurs. Optimization bugs may depend on specific releases, development versions, source revisions, or configurations, and a reported failure may span more than one compiler version. 
Reproduction therefore requires more than generating code. The appropriate compiler environment must be identified, obtained or built, configured with the reported optimization settings, and then used to validate the observed behavior. Our validation process already required several mechanisms, including Compiler Explorer, Docker environments, and locally built GCC versions. 
This suggests a broader role for AI in future compiler bug reproduction. Rather than using a language model only for PoC generation, a multi-agent workflow could coordinate report interpretation, compiler version selection, environment preparation, execution, and validation. Such a workflow would extend AI assistance from test case construction to the complete reproduction process, where environment configuration and validation remain necessary steps that are not addressed by PoC generation alone.
\section{Threats to Validity}
\parhead{Literature selection and representativeness }
Our bug dataset is primarily constructed from defects reported in prior compiler testing studies. The collected cases therefore reflect both the capabilities of existing testing techniques and the bugs that authors chose to report, rather than the complete population of optimization bugs in GCC and LLVM. Our literature collection is also bounded by the selected databases, search terms, publication period, and venue scope. We mitigate this limitation through manual screening and backward reference tracing, but relevant studies may still be missed. Accordingly, the observed bug characteristics should be interpreted as describing the collected literature-conditioned dataset rather than the complete population of compiler optimization bugs.

\parhead{Classification and interpretation }
Repository reports do not always provide explicit or consistently structured information for every attribute analyzed in this study. Some classifications therefore require interpretation of developer comments, optimization settings, patches, compiler components, and observed behavior. This is particularly relevant to pass/module attribution and inferred root causes, for which GPT-4o is used to analyze repository evidence when explicit information is unavailable. The resulting assignments are manually checked against the corresponding reports, but we do not perform independent double annotation or agreement analysis. Fine-grained results involving inferred pass/module or root-cause labels should therefore be interpreted with this limitation. To reduce uncertainty, we cross-check multiple sources of repository evidence when available and leave attributes unknown when the available evidence is insufficient.

\parhead{Cross compiler comparability }
Observed differences between GCC and LLVM may partly reflect differences in compiler architecture, repository organization, reporting conventions, and artifact preservation practices. For example, the substantially different availability and representation of PoCs across the two compilers may be influenced by how their respective issue tracking ecosystems preserve source code and intermediate representation artifacts. We therefore interpret these results as differences in the observed cases and available artifacts rather than as evidence of differences in compiler or community quality.

\parhead{PoC reconstruction and reproduction } 
Reconstructed PoCs may reproduce the reported failure without recovering the exact original program, complete toolchain context, or all environment-specific settings used when the bug was first reported. Compiler Explorer, Docker environments, and locally built compiler versions may also differ from the original execution environment even when the same compiler version is used. Our reconstruction process additionally depends on GPT-4o, and different language models may produce different candidate artifacts. We reduce these risks by accepting generated PoCs only after manual consistency checking and repeated validation against the reported failure behavior, compiler version, and optimization settings.
\section{Related Work}

In this section, we review prior research on C and C++ compiler testing and empirical studies of compiler bugs, with particular attention to compiler optimization.

\parhead{Compiler Testing}
Many research has investigated automated techniques for detecting
compiler defects. General purpose approaches include random and differential test
generation, as exemplified by Csmith~\cite{Yang2011Csmith} and
YARPGen~\cite{Livinskii2020YARPGen}, as well as extensions that broaden the
generated program space or reuse existing programs and bug reports~\cite{EvenMendoza2022CsmithEdge,Tu2022RemGen,Zhong2022Enriching,
Chen2023MemoizedConfig}. Other techniques generate semantics preserving program
variants, including EMI~\cite{Le2014EMI} and related transformation based
approaches~\cite{Wu2025OptimizationGuided}, or use coverage guided and learning
based fuzzing such as GrayC~\cite{EvenMendoza2023GrayC} and
DSmith~\cite{Xu2020DSmith}.

Moreover, some work focuses more directly on compiler optimization.
These approaches exercise optimization sequences~\cite{Jiang2022CTOS},
optimization passes and loops~\cite{Livinskii2023LoopFuzzing},
LLVM IR transformations~\cite{Liu2023FLUX}, compilation configurations~\cite{Wu2025ATLAS}, and optimization guided mutation or validation~\cite{Zeng2024CTHist,Kwon2025OptiMuzz}. Related studies also target missed or ineffective optimizations through optimization sensitive program constructions~\cite{Theodoridis2022DeadCode,Gao2024ShootYourself}. Formal validation provides
a complementary mechanism for checking whether compiler transformations preserve
semantics, including Alive2~\cite{Lopes2021Alive2} and subsequent work combining
translation validation with fuzzing or backend verification~\cite{Fan2024FormalFuzzing,Berger2025ARMtv}.

In addition, several testing techniques target to bug isolation and diagnosis~\cite{Chen2019WitnessIsolation,Chen2020MemoizedIsolation,
Liu2024EnhancedMutation,Qi2025AutoCBI}, as well as recent learning and
LLM assisted approaches such as Fuzz4All~\cite{Xia2024Fuzz4All} and
WhiteFox~\cite{Yang2024WhiteFox}. Other studies focus on particular classes of
compiler failures, including warning defects~\cite{Tang2022CompilerWarnings},
debug information errors~\cite{DiLuna2021Debuggers}, sanitizer bugs~\cite{Li2024UBFuzz}, and compiler introduced security failures~\cite{Xu2023SilentBugs}. Methodological work has also examined how fuzzing
techniques should be evaluated and compared~\cite{Schloegel2024PrudentFuzzing}.

Together, these studies provide diverse mechanisms for exposing compiler failures,
including defects associated with optimization. Compared to them, our study examines the optimization
bugs reported across this body of work and connects them with the corresponding
GCC and LLVM repository evidence.

\parhead{Empirical Studies of Compiler Bugs}
Several studies have empirically investigated compiler defects and the effectiveness
of compiler testing. Sun et al.~\cite{Sun2016BugsStudy} analyzed GCC and LLVM
bug reports to characterize compiler bug symptoms, root causes, and affected
components. Chen et al.~\cite{chen2016empirical} compared multiple compiler
testing techniques and examined differences in their ability to expose compiler
defects. Marcozzi et al.~\cite{Marcozzi2019CompilerFuzzing} investigated the
practical relevance of compiler fuzzing and the extent to which fuzzing discovered
bugs affect real compiler development. More recent studies have examined compiler
bugs in real development and the workarounds adopted in response to them~\cite{Zhong2025RealDevelopment,He2025Workarounds}.

Optimization bugs have also been studied directly. Zhou et al.~\cite{Zhou2021OptEmpirical} collected optimization bugs from GCC and LLVM repositories and analyzed their symptoms, root causes, affected optimization components, and related characteristics. Their taxonomy provides useful dimensions
for understanding optimization failures and informs part of the classification used
in our study. Unlike repository centered studies, our analysis begins with bugs
reported by compiler testing research and traces them to their corresponding
repository records. This allows us to examine the characteristics of optimization
bugs exposed by prior testing studies together with the availability,
representation, and reproducibility of their associated artifacts across GCC
and LLVM.
\section{Conclusion and Future Work}
\label{sec:conclusion}

This paper presents a cross compiler empirical study of optimization bugs reported by prior compiler testing research. Our analysis shows both common patterns and substantial differences between GCC and LLVM. Wrong code is the most frequent failure type in both compilers, while the distributions of affected components and optimization passes differ considerably. The two compilers also provide very different support for subsequent reproduction and analysis. Most GCC bugs in our dataset do not preserve an original PoC, whereas all valid LLVM cases provide one, with LLVM artifacts spanning both source code and intermediate representation. For the 132 GCC bugs without original PoCs, our AI assisted procedure successfully generated standalone PoCs that were subsequently validated against the reported failures.

These findings provide an empirical basis for future optimization focused compiler testing. We plan to investigate how recurring bug characteristics, affected compiler processes, and triggering contexts can guide test generation and mutation toward underexplored optimization behavior. The reconstructed and validated PoCs can also serve as reusable inputs for studying optimization space exploration and evaluating compiler testing techniques. More broadly, future testing should account for differences in compiler infrastructure and artifact representation rather than treating optimization bugs as a uniform class across compilers.

{   
    \balance
	\newpage
	\bibliographystyle{unsrt}
	\bibliography{related}
}

\end{document}